\documentclass[a4paper,10pt,amsmath,amssymb,nofootinbib,onecolumn,
floats,longbibliography,aps,prd]{revtex4-2}
\usepackage{subcaption}
\usepackage[dvipsnames]{xcolor}
\usepackage{graphicx}\usepackage{comment}
\usepackage[colorlinks=true,citecolor=blue]{hyperref}
\usepackage{ulem}
\usepackage{soul}
\setstcolor{Green}
\usepackage{cancel}
\usepackage{mathrsfs}
\usepackage{tcolorbox}
\usepackage{booktabs} 
\usepackage{tabularx} 
\usepackage{hyperref}
\usepackage{array}
\usepackage{makecell}
\newcommand{\vcell}[1]{%
  \raisebox{7pt}%
    [\dimexpr\height+3pt\relax]%
    [\dimexpr\depth+3pt\relax]%
    {\begin{tabular}[c]{@{}c@{}}#1\end{tabular}}%
}

\begin{document}

\title{Observational constraints on spacetime regularization:\\ combining black holes and cosmology}

\author{Vania Vellucci}
	\email{vellucci@qtc.sdu.dk}
\affiliation{Quantum Theory Center ($\hbar$QTC) \& D-IAS, IMADA at Southern Denmark Univ.,\\ Campusvej 55, 5230 Odense M, Denmark.}

\begin{abstract}
 Spacetime singularities arise naturally in General relativity both in black holes and in cosmological evolution. In this article we work within a spherically symmetric modified-gravity framework in which the same field equations admit both regular black hole solutions and a regular cosmological evolution. In both settings we can introduce a regularization scale $\ell$ that characterizes the regime in which regularization effects become important. We consider observational constraints on $\ell$ coming from both black holes and cosmological observations: quasinormal-modes, tidal deformability and black-hole shadows, together with the primordial helium abundance and the effective number of neutrino species. In the black hole sector the strongest constraint comes from ringdown measurements that bound $\ell/M\lesssim0.4$, corresponding to $\ell\lesssim10^5\,\mathrm{m}$ for a representative $100\,M_\odot$ remnant. In the cosmological sector,  the strongest constraint comes from primordial helium abundance: $\ell\lesssim10^8\,\mathrm{m}$. The family of theories considered here generically predict an \textit{upward} quasinormal-mode frequency shift, a \textit{smaller} shadow radius, a \textit{lower} helium abundance, and a \textit{larger} effective number of neutrinos, yielding a consistent cross-sector signature of spacetime regularization that can be exploited to break degeneracies with other physical or astrophysical effects.
\end{abstract}

\maketitle

\section{Introduction}
Spacetime singularities are a generic prediction of classical general relativity
(GR): they arise both in gravitational collapse and in cosmological expansion,
marking a loss of predictability and, ultimately, the breakdown of the theory
itself. It is commonly expected that a consistent theory of gravity will
resolve them, replacing singular spacetimes with regular, geodesically complete
geometries. This expectation has frequently been explored through effective
models that regularise either the black-hole interior or the cosmological Big
Bang singularity, while recovering GR in the appropriate limits.

In the black-hole context, this programme can be traced back to Bardeen's
original proposal~\cite{Bardeen1968}; it has since grown to encompass broad
families of regular-black-hole (RBH) solutions, including exact constructions
in general relativity coupled to nonlinear electrodynamics~\cite{AyonBeatoGarcia2000,FanWang2016}
and in higher-derivative and nonlocal
gravity~\cite{Bueno:2025zaj,Bueno:2026oyg,   dePaulaNettoEtAl2024}. A parallel
programme in cosmology seeks to replace the Big Bang singularity with a bounce
or with an asymptotically regular phase, as occurs, for instance, in loop
quantum cosmology~\cite{AshtekarSingh2011}, limiting-curvature modified-gravity~\cite{ChamseddineMukhanov2017}, and higher-derivative
gravity~\cite{Borissova:2026klg,Fernandes:2025fnz}. In all these constructions,
one can identify a new physical length scale entering the metric. We shall
refer to it as the \textit{regularisation parameter} $\ell$: it characterises
the regime in which regularisation effects become important. In the limit
$\ell\rightarrow0$, the models reduce to the corresponding singular solutions
of GR, while $\ell$ can in turn be related to the couplings of the underlying gravitational theory.

In both sectors, regularisation gives rise to a range of phenomenological
consequences. Despite their close conceptual relation, however, the black-hole
and cosmological sectors have largely been investigated in isolation, often
through unrelated constructions and with no \textit{a priori} connection
between the scale that regularises a black-hole interior and that governing the
early universe. The present work is a first step towards bringing the two
sectors together, both to constrain $\ell$ and to test spacetime regularisation
more generally. Such a comparison can do more than provide independent bounds:
it may also help break degeneracies with other beyond-GR physics or astrophysical
effects capable of mimicking a given signature. In this respect, a particularly
useful consistency check is whether the relative signs and magnitudes of the
corrections agree across independent observables.

In this work, we rely on the framework developed in
Refs.~\cite{Boyanov:2025pes,Carballo-Rubio:2025ntd}. Under spherical symmetry,
it provides the most general deformation of the Einstein tensor by an
identically conserved tensor constructed from derivatives of the metric up to
second order. This allow us to derive  spherically symmetric regular black holes and regular cosmological solutions from the same field equations.
Concretely, we consider three black-hole observables, ringdown quasinormal modes, tidal deformability, and shadow radius, 
and three cosmological observables, the primordial helium abundance,
the effective number of neutrino species, and the late-time expansion history
probed by cosmic chronometers.

The paper is organised as follows. Section~2 reviews the field-theoretic
framework and derives, for a particular family of theories, both the regular
black-hole metrics and the corresponding regular cosmological solutions.
Sections~3 and~4 are devoted, respectively, to the black-hole and cosmological
constraints. Finally, Sec.~5 summarises our results, discusses the coherence of
the different bounds, and outlines possible directions for future work.

\section{Models and effective field equations}\label{sec:vacuum}
The detailed choice of regular black-hole and regular cosmological model is not expected to alter qualitatively the observational signatures considered below, nor the order of magnitude of the resulting constraints on the regularising parameter $\ell$. Nevertheless, at least under spherical symmetry, the two models can be selected in a mutually consistent fashion. Within the framework of Ref.~\cite{Carballo-Rubio:2025ntd}, both regular-black-hole and regular-cosmological solutions arise from the same class of spherically symmetric field equations, without the need to specify a complete four-dimensional action from the outset. For the reader's convenience, we briefly review this construction below.

The starting point is the most general set of field equations for spherically symmetric gravitational fields in which the Einstein tensor is deformed into a conserved tensor constructed from derivatives of the metric up to second order:
\begin{equation}\label{eq:sphnew}
\mathscr{G}_{\mu\nu}(q,r)=\frac{1}{r^2}\mathscr{E}_{ab}\delta^a_\mu\delta^b_\nu-\frac{1}{4}r\mathscr{F}\gamma_{ij}\delta^i_\mu\delta^j_\nu=8\pi T_{\mu\nu},
\end{equation}
where
\begin{align}\label{eq:geneqs1}
\mathscr{E}_{ab}(q,r)&=\bm{\beta}\nabla_a\nabla_b r-q_{ab}\left(\frac{1}{2}\bm{\alpha}+\bm{\beta}\square r \right)+\left(\partial_\chi\bm{\alpha}-\partial_r\bm{\beta} \right)\nabla_ar\nabla_br
,\\
\mathscr{F}(q,r)&=-\bm{\beta}\mathcal{R}+2\partial_r\bm{\beta}\square r+\partial_r\bm{\alpha}+2\partial_\chi\bm{\beta}\left(\left(\square r\right)^2-\nabla_a\nabla_b r\nabla^a\nabla^br\right)\nonumber\\
&-2\partial_r\left(\partial_\chi\bm{\alpha}-\partial_r\bm{\beta}\right)\chi-2\left(\partial_\chi\bm{\alpha}-\partial_r\bm{\beta} \right)\square r-2\partial_\chi\left(\partial_\chi\bm{\alpha}-\partial_r\bm{\beta}\right)\nabla_a r\nabla^a\chi,\label{eq:geneqs2}
\end{align}
Here, $\chi=\nabla_a r\nabla^a r$, while $r(x)$ denotes the dilaton field appearing in a metric ansatz of the ``warped product'' form~\cite{ONeillbook}:
\begin{equation}\label{eq:symred}
g_{\mu\nu}(y)\text{d}y^\mu\text{d}y^\nu=q_{ab}(x)\text{d}x^a\text{d}x^b+r^2(x)\gamma_{ij}\text{d}\theta^i\text{d}\theta^j.
\end{equation}
In these expressions, $q_{ab}(x)$ is a two-dimensional metric and $\mathcal{R}$ denotes its Ricci scalar.


The spherically symmetric Einstein equations are recovered for the particular choice
\begin{equation}\label{eq:grchoicesalphabeta}
\bm{\alpha}^{\rm(GR)}=-2(\chi-1),\quad \bm{\beta}^{\rm(GR)}=-2r,
\end{equation}
In what follows, we assume that $\bm{\alpha}$ and $\bm{\beta}$ are nontrivial functions whose asymptotic behaviour as $r\rightarrow\infty$ agrees with Eq.~\eqref{eq:grchoicesalphabeta}. We further impose the integrability condition
\begin{equation}\label{eq:intcond}
\partial_\chi\bm{\alpha}-\partial_r\bm{\beta}=0. 
\end{equation}

Under this assumption, one may always introduce a potential function satisfying
\begin{equation}\label{eq:alphabetaomegadef}
\frac{\partial\bm{\Omega}}{\partial r}=\bm{\alpha},\quad \frac{\partial\bm{\Omega}}{\partial \chi}=\bm{\beta}.
\end{equation}

Among the theories described above, entire classes admit both regular black-hole and regular-universe solutions. For homogeneous and isotropic cosmological solutions to exist, the Lie derivative of the tensor $G_{\mu\nu}$ along the translational Killing vectors must vanish. This requirement is met when the functions $\bm{\alpha}$ and $\bm{\beta}$ can be decomposed as
\begin{equation}\label{eq:alpha_beta_cosmo}
\bm{\alpha}=2(1-\chi)\bm{A}\left(\frac{1-\chi}{r^2}\right),\quad \bm{\beta}=-2r\bm{B}\left(\frac{1-\chi}{r^2}\right).
\end{equation}

The integrability condition in Eq.~\eqref{eq:intcond} then translates into an additional relation between the functions $\bm{A}$ and $\bm{B}$:
\begin{equation}
\bm{A}+\psi\bm{A}'=\bm{B}-2\psi\bm{B}',
\label{eq:constraint_AB}
\end{equation}
where $\psi\equiv(1-\chi)/r^2$, and primes denote derivatives with respect to this variable. It is also useful to introduce the combination
\begin{equation}\label{eq:G_def}
    \mathcal{G}(\psi) \equiv A(\psi) + 2B(\psi)\,,
\end{equation}
in terms of which the modified Friedmann equation takes a particularly simple form. We shall focus on the family containing the Hayward model,
\begin{equation}
    \mathcal{G} = 3/(1-\psi\ell^2)^n
\end{equation}
The functions characterising this family of theories are therefore
\begin{equation}\label{eq:ABn}
    A_n(\psi) = \frac{1-(2n+1)\psi\ell^2}{(1-\psi\ell^2)^{n+1}}\,, \qquad
   B_n(\psi)= \frac{1 + (n-1)\psi\,\ell^2}{\left(1 - \psi\,\ell^2\right)^{n+1}}\,.
\end{equation}
Through the ansatz~\eqref{eq:alpha_beta_cosmo}, these functions determine the gravitational functions $\bm{\alpha}$ and $\bm{\beta}$. Integrating $\partial_\chi\Omega=\beta$ and $\partial_r\Omega=\alpha$ then gives the potential
\begin{equation}\label{eq:Omega_n}
    \Omega_n(r,\chi) = \frac{2(1-\chi)\,r^{2n+1}}{\left[r^2 - (1-\chi)\ell^2\right]^n}\,,
\end{equation}
which satisfies $\Omega_n\to2(1-\chi)r$ as $\ell\to0$, thereby recovering general relativity.
\subsection{Black hole solutions}
A general static, spherically symmetric line element can be written, without loss of generality, as
\begin{equation}
    ds^2= -h(r)dt^2+  \frac{dr^2}{f(r)}+ r^2 d\Omega^2,
    \label{eq:metric_back}
\end{equation}
For this geometry, $\chi=f(r)$, and the vacuum equations obtained by setting $T_{ab}=0$ in Eq.~\eqref{eq:sphnew} reduce to the algebraic relation $\Omega(r,f)=4M$. The normalisation has been chosen so that $M$ coincides with the ADM mass.

Specialising to the theories in Eq.~\eqref{eq:Omega_n}, let us introduce the dimensionless variables
\begin{equation}
    \eta \equiv \frac{(1-f)\ell^2}{r^2}\,, \qquad
    w(r) \equiv \frac{2M\ell^{2}}{r^{3}}\,,
\end{equation}

The algebraic field equation then becomes
\begin{equation}\label{eq:eta_eq}
    \frac{\eta}{(1-\eta)^n} = w(r)\,.
\end{equation}
For each $n$, Eq.~\eqref{eq:eta_eq} is a polynomial equation of degree $n$ in $\eta$ and possesses a unique physical root satisfying $\eta\in[0,1)$ for every $r>0$. Once this root is selected, the metric function follows from $f(r)=1-\eta(r)r^2/\ell^2$.

For $n=1$, Eq.~\eqref{eq:eta_eq} is linear and reproduces the Hayward metric~\cite{Hayward:2005gi}:
\begin{equation}
    f_1(r) = 1 - \frac{2Mr^2}{r^3 + 2M\ell^2}\,.
\end{equation}
For $n=2$, the same equation is quadratic, and its physical root gives
\begin{equation}
    f_2(r) = 1 - \frac{r^2}{\ell^2}\;\frac{r^3 + 4M\ell^2
    - \sqrt{r^3(r^3 + 8M\ell^2)}}{4M\ell^2}\,.
\end{equation}

The resulting geometries have finite curvature scalars everywhere. In particular, close to $r\rightarrow0$ the metric function behaves as
\begin{equation}
     f(r) = 1 - \frac{r^2}{\ell^2} + \mathcal{O}(r^{3})\,,
\end{equation}
Their causal structure, on the other hand, depends on $n$ and $\ell$ through the number and location of the horizons, determined by $f(r_\pm)=0$. For every $n$, there exists a critical value $\ell_\mathrm{extr}(n)$: an even number of horizons is present when $\ell<\ell_\mathrm{extr}$, a single degenerate horizon occurs at $\ell=\ell_\mathrm{extr}$, and no horizon exists for $\ell>\ell_\mathrm{extr}$. In the latter case, the geometry describes a horizonless ultracompact object. For $n=1$, the critical value is $\ell_\mathrm{extr}=4M/(3\sqrt{3})$~\cite{Hayward:2005gi}.
\subsection{Cosmological solutions}\label{sec:cosmology}
For the cosmological sector, it is convenient to write the metric in the form
\begin{equation}
g_{\mu\nu}(y)\text{d}y^\mu\text{d}y^\nu=-\text{d}t^2+\frac{a(t)^2}{1-KR^2}\text{d}R^2+a(t)^2 R^2\text{d}\Omega^2,
\end{equation}
where we use the coordinates $\{x^0,x^1\}=\{t,R\}$. The connection with the notation introduced in  \eqref{eq:symred} is made explicit by the identifications
\begin{equation}
q_{ab}(x)\text{d}x^a\text{d}x^b=-\text{d}t^2+\frac{a(t)^2}{1-KR^2}\text{d}R^2,\quad r(x)=a(t)R,
\end{equation}
together with
\begin{equation}
\chi=1-R^2\left(K+\dot{a}^2\right).    
\end{equation}
The modified Friedmann equation then takes the compact form
\begin{equation}\label{eq:mod_friedmann}
 \psi \, \mathcal{G}(\psi) = 8\pi\rho.
\end{equation}
For the matter sector, we consider a massless perfect fluid satisfying
\begin{equation}\label{eq:radiation_eos}
    p = \frac{\rho}{3}\,, \qquad \rho = \frac{\rho_0}{a(t)^4}\,,
\end{equation}
which describes a radiation fluid, as appropriate to the early universe. Restricting to the spatially flat case $K=0$, the theories in Eq.~\eqref{eq:Omega_n} turn the modified Friedmann equation~\eqref{eq:mod_friedmann} into

\begin{equation}\label{eq:friedmann_power}
    3H^2 \left(1 - H^2 \ell^2\right)^{-n} = \frac{8\pi\rho_0}{a^4}\,,
\end{equation}
For $n=1$, the same theory that gives the Hayward regular black hole in the static vacuum sector, this equation admits a closed implicit solution:
\begin{equation}
    t(\bar{a})=\frac{\ell}{2}\left[\sqrt{1+\bar{a}^4}+\ln \frac{\tilde{a}^2}{1+\sqrt{1+\tilde{a}^4}}\right]+C
\end{equation}
where $\tilde{a}=a/(\rho_0\ell^2/3)^{1/4}$. Its two asymptotic regimes are
\begin{equation}\label{eq:asymptotics}
    a(t) \sim \begin{cases}
      \, e^{t/\ell} & \text{for } t \to -\infty, \\[6pt]
       \,\,\,\!\! t^{1/2} & \text{for } t \to +\infty .
    \end{cases}
\end{equation}
All curvature scalars remain finite along this solution. Although the scale factor tends asymptotically to zero in the remote past, the Hubble rate remains finite and approaches the constant value $H_\mathrm{max}=1/\ell$ as $t\to-\infty$.

\section{Constraints from black-hole observations}

\subsection{Quasinormal modes}\label{sec:QNM}
Ringdown spectroscopy provides a direct probe of departures from the Kerr
geometry. Using a full inspiral--merger--ringdown pSEOBNR analysis, the latest
hierarchical combination of GWTC-5.0 events constrains the fractional
deviations of the dominant QNM from its GR value, at the $90\%$ confidence
level, as~\cite{LIGOScientific:2026oim}:
\begin{equation}
\delta\hat\omega_{220} = 0.01^{+0.03}_{-0.03}\, ,
\qquad
\delta\hat\tau_{220} = 0.09^{+0.13}_{-0.10}\, .
\end{equation}
Here we have defined
\begin{equation}
    \begin{aligned}
\omega_{\ell m 0} & =\omega_{\ell m 0}^{\mathrm{GR}}\left(1+\delta \hat{\omega}_{\ell m 0}\right), \\
\tau_{\ell m 0} & =\tau_{\ell m 0}^{\mathrm{GR}}\left(1+\delta \hat{\tau}_{\ell m 0}\right) .
\end{aligned}
\end{equation}
For the Hayward and Bardeen metrics, we compute the 220 mode in the test-field approximation through a direct-integration shooting method~\cite{Pani:2013pma}. Requiring the resulting deviation to fall within the $90\%$ credible region yields
\begin{equation}
\frac{\ell}{M} \lesssim 0.443 \ \ (\text{Bardeen}), \qquad
\frac{\ell}{M} \lesssim 0.439 \ \ (\text{Hayward}),
\end{equation}
For a representative stellar-mass  remnant with $M\sim100\,M_\odot$, this translates into
\begin{equation}
\ell \lesssim 0.44\times100\,M_\odot \sim 10^{5}\,\mathrm{m}\, .
\end{equation}

We quote the results for two specific models to emphasise that the
corresponding bounds on $\ell$ are very similar. More generally, within the
polynomial examples considered here, the result depends only weakly on the
detailed model: RBHs whose metric functions approach Schwarzschild through
power-law corrections in $1/r$ produce, at fixed $\ell/M$, QNM shifts with the
same sign and order of magnitude. The main exception is represented by models
such as the Dymnikova black hole~\cite{Dymnikova1992}, for which the corrections
to Schwarzschild are exponentially, rather than polynomially, suppressed. In
that case, the $90\%$ credible interval excludes no value of $\ell/M$ before the
horizon disappears; for $\ell>\ell_{extr}(M)$ the constraining
power depends on whether long-lived modes or echoes can be
detected. Nevertheless, both ringdown and shadow observations confirm the
presence of a light ring around the observed object. Consequently, even for
this class of models one still obtains the order-of-magnitude requirement
$\ell/M=\mathcal{O}(1)$. At larger values of $\ell/M$, all these geometries
describe objects without a light ring.

A caveat is in order. The astrophysical black holes probed through ringdown observations are spinning, whereas the estimates above refer to static geometries. For a fixed value of $\ell$, rotating regular black holes generically display larger departures from GR than their nonrotating counterparts~\cite{PengHuang2025,PedrottiVagnozzi2024,Franzin:2022iai}; the bound obtained here is therefore conservative. Even at very high spin, however, where the relative deviation may be larger by as much as ten percent, the order of magnitude of the constraint on $\ell/M$ is unchanged.

A second caveat concerns the use of the test-field approximation. In Ref.~\cite{FranzinLiberatiVellucci2024}, the QNM spectra of Bardeen-like and Simpson--Visser geometries were studied both for test fields and for linear gravitational perturbations, with effective matter models sourcing the backgrounds. Much as in the spinning case, including the gravitational coupling of the perturbations typically enhances the departure of the QNM spectrum from its GR counterpart relative to the test-field treatment adopted here. The quoted bound on $\ell/M$ is therefore conservative in this respect as well.

It is also worth recording the sign of the shift. For the polynomial RBH examples considered here, $\delta\hat\omega_{220}$ is positive. The notable exception is the Simpson--Visser model, whose geometry interpolates between a regular black hole and a traversable wormhole and consequently has a different global structure~\cite{SimpsonVisser2019}. The sign of the shift thus provides an additional handle with which to assess the internal coherence of constraints obtained from different observables.
\begin{figure}
    \centering
    \includegraphics[width=0.55\linewidth]{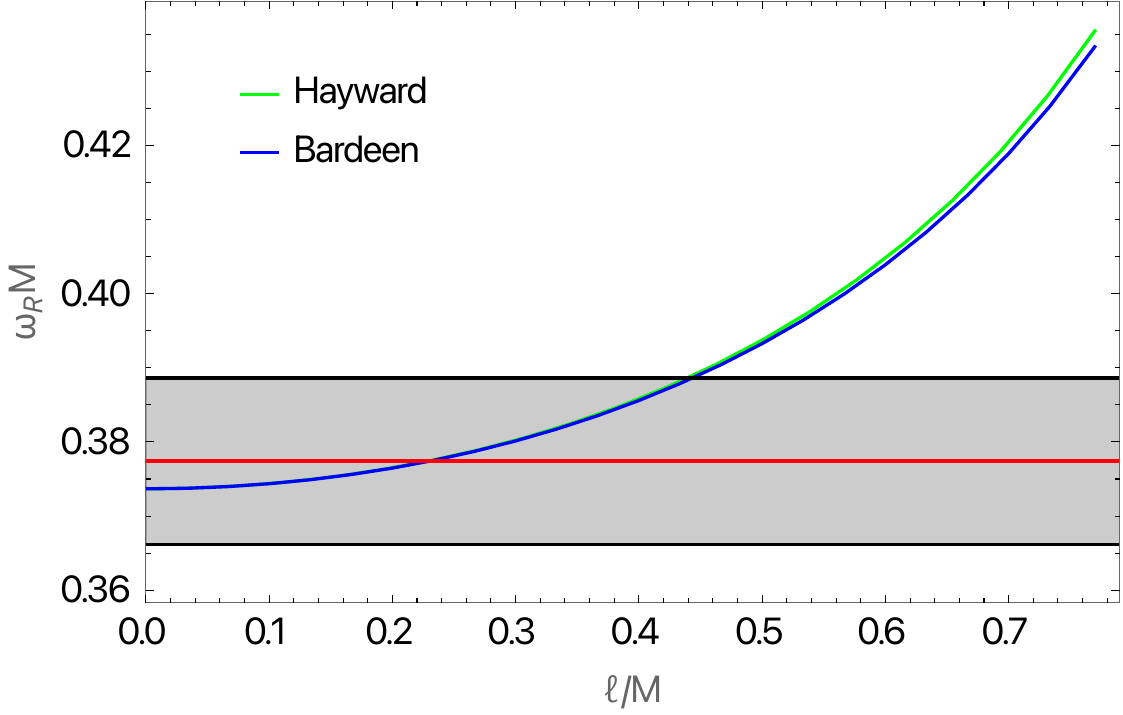}
    \caption{Real part of the fundamental $\ell=2$ quasinormal-mode frequency for two regular-black-hole models. The red line denotes the central value inferred in Ref.~\cite{LIGOScientific:2026oim}, while the gray shaded region indicates the corresponding $90\%$ credible interval. }
    \label{fig:placeholder}
\end{figure}
\subsection{Tidal deformability}\label{sec:TLN}

Tidal Love numbers (TLNs) quantify the linear response of a compact object to an external tidal field. In four-dimensional vacuum general relativity, the static TLNs of isolated Schwarzschild and Kerr black holes vanish~\cite{BinningtonPoisson2009,IvanovZhou2023}. A nonzero measurement would therefore signal a departure from the vacuum GR description.

For representative regular black holes, the tidal response has been computed both in the test-field approximation and for gravitational perturbations, the latter within GR coupled to nonlinear electrodynamics~\cite{CovielloVellucciLehner2025,WangEtAl2025TLN}. Although the response is nontrivial, the two treatments agree qualitatively: $k_2$, the dimensionless TLN associated with $l=2$ perturbations, is generically nonzero, grows monotonically with $\ell/M$, and vanishes smoothly as $\ell\to0$, as required by the matching to Schwarzschild. Depending on the metric, multipole, and perturbation sector, the leading corrections to GR are typically quadratic or quartic in the regularisation parameter.

The strongest publicly available observational constraint on black-hole tidal deformability reported to date comes from GW250114. Ref.~\cite{AndresCarcasonaSantoro2025} gives the $90\%$ upper limits $\Lambda_1<28.2$, and $\Lambda_2<45.7$ for the two binary components, corresponding, in the conventions of that analysis, to the dimensionless Love-number bounds $k_{2,1}<42.4$ and $k_{2,2}<69.5$. These limits are far larger than the corrections predicted for stellar-mass regular black holes in Refs.~\cite{CovielloVellucciLehner2025,WangEtAl2025TLN}; they are therefore not yet competitive with the QNM constraint discussed in Sec.~\ref{sec:QNM}. The situation should improve as detector sensitivities increase and a larger number of high-SNR events becomes available. Extreme-mass-ratio systems in the LISA band are especially promising, since the tidal contribution can accumulate over many orbital cycles.

\subsection{Shadow}\label{sec:shadow}

Horizon-scale images obtained by the Event Horizon Telescope (EHT)~\cite{EHTM87_VI,EHTSgrA_VI} provide a further, independent probe of $\ell$, while sampling the same near-light-ring region of the geometry. For a static and spherically symmetric metric described by $f(r)$, the shadow seen by a distant observer is circular, with radius
\begin{equation}
  r_{\rm sh} = \frac{r_{\rm ph}}{\sqrt{f(r_{\rm ph})}}\,,
  \qquad
  2f(r_{\rm ph}) = r_{\rm ph}f'(r_{\rm ph})\,,
\end{equation}
where $r_{\rm ph}$ denotes the radius of the outer photon sphere. In the GR limit $\ell\to0$, one recovers $r_{\rm ph}=3M$ and $r_{\rm sh}=3\sqrt{3}\,M\simeq5.20\,M$. Within the family of theories in Eq.~\eqref{eq:Omega_n}, the RBH shadow radius decreases monotonically with $\ell/M$ relative to its Schwarzschild value. Expanding around Schwarzschild, the leading fractional deviation is
\begin{equation}
  \delta \equiv \frac{r_{\rm sh}-r_{\rm sh}^{\rm Sch}}{r_{\rm sh}^{\rm Sch}}
  \simeq -\frac{2}{9}\,n\left(\frac{\ell}{M}\right)^2
  +O\!\left(\frac{\ell}{M}\right)^4\,.
\end{equation}
The sign of this correction is already informative: within the model, the shadow shrinks, so that $\delta<0$.

\begin{figure}
    \centering
    \includegraphics[width=0.5\linewidth]{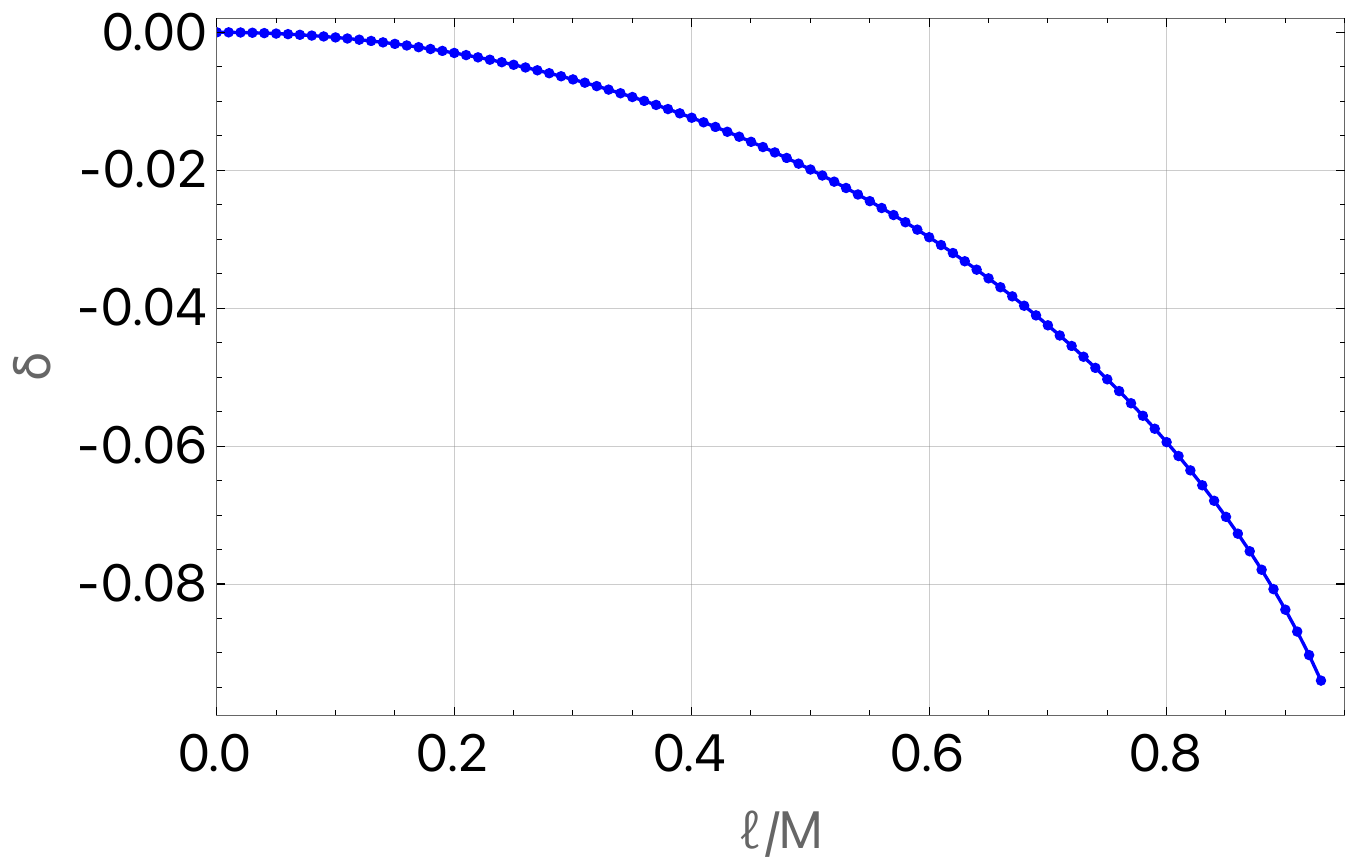}
    \caption{Fractional deviation of the static Hayward shadow radius from its Schwarzschild value as a function of the regularisation parameter.}
    \label{fig:shadow}
\end{figure}

The EHT analysis relates the measured diameter of the bright emission ring to that of the underlying shadow through GRMHD modelling and an independent measurement of the mass-to-distance ratio~\cite{EHTSgrA_VI,Vagnozzi2022}. For Sgr~A$^*$, this procedure gives $\delta=-0.04^{+0.09}_{-0.10}$ when the Keck stellar-orbit calibration is adopted, and $\delta=-0.08^{+0.09}_{-0.09}$ for the VLTI calibration~\cite{EHTSgrA_VI}. In the static Hayward case ($n=1$), all the numerical values of the light-ring radius displayed in Fig.~\ref{fig:shadow} lie within the EHT band. The static calculation therefore supplies no additional bound beyond the requirement that the geometry possess an outer light ring, in agreement with Ref.~\cite{Vagnozzi2022}.

Analyses of rotating regular metrics~\cite{WaliaGhoshMaharaj2022} find somewhat stronger constraints, although the precise bound on $\ell/M$ depends on the assumed black-hole spin. The reason is that rotation is partially degenerate with regularisation: both effects shrink the horizon radius. For cores whose deviations are exponentially suppressed, such as the Dymnikova model~\cite{Dymnikova1992}, the geometry in the neighbourhood of the photon sphere can instead remain extremely close to Schwarzschild, leaving horizon-scale imaging with little leverage on the core scale.
An important point is that a constraint of the same order of magnitude on
$\ell/M$ translates into a much weaker constraint on $\ell$ than the one
obtained from ringdown observations of stellar-mass black holes. This is
because Sgr A$^*$ is a supermassive black hole, with
$M\sim 10^6 M_{\odot}$, so that
\begin{equation}
    \ell/M \lesssim O(1) \rightarrow\ell\lesssim 1\times 10^6 M_{\odot}
    \sim 10^9\,{\rm m}.
\end{equation}

\section{Constraints from cosmology}

We now turn to cosmology and derive observational bounds on the length scale
$\ell$ characterising the regular solutions of Sec.~\ref{sec:cosmology}. We
begin with the $n=1$ theory, $\mathcal{G}=3/(1-\psi\ell^2)$, which in the static
vacuum sector gives the Hayward regular black hole. Its modified Friedmann
equation can be written as
\begin{equation}\label{eq:H_mod}
    H^2 = \frac{H_\mathrm{GR}^2}{1 + H_\mathrm{GR}^2\,\ell^2}\,,
\end{equation}
where $H_\mathrm{GR}^2\equiv8\pi G\rho/3$ is defined solely in terms of the
energy density $\rho$. Since the modified Einstein tensor is identically
conserved, the conservation equation $\nabla_\mu T^{\mu\nu}=0$ continues to
hold. The standard scalings $\rho\propto a^{-4}$ for radiation,
$\rho\propto a^{-3}$ for matter, and $T\propto1/a$ are therefore unchanged.
What is modified is only the relation between $H$ and $\rho$, or equivalently
between $H$ and $T$: at fixed density or temperature\footnote{Equivalently, at
fixed scale factor $a$.}, the expansion rate is \emph{smaller} than in GR, with
fractional deviation
\begin{equation}\label{eq:deltaH}
    \frac{\delta H}{H} \equiv \frac{H - H_\mathrm{GR}}{H_\mathrm{GR}} 
    \approx -\frac{H_\mathrm{GR}^2\,\ell^2}{2}\,,
\end{equation}
valid for $H_\mathrm{GR}^2\ell^2 \ll 1$.

\subsection{Helium abundance}\label{sec:BBN}

Big Bang nucleosynthesis (BBN) provides an early-universe probe of $\ell$. The primordial ${}^4$He abundance $Y_p$ is fixed by the neutron fraction $X_n$ at the onset of nucleosynthesis; the latter, in turn, depends on the competition between the weak-interaction rate $\Gamma_w$ and the Hubble expansion rate $H$ around the freeze-out temperature $T_f$.

\subsubsection{Change in the freeze-out temperature}

In the standard cosmological picture, the weak processes
\begin{equation}
    \nu_e + n \leftrightarrow p + e^-\,, \qquad
    e^+ + n \leftrightarrow p + \bar{\nu}_e\,, \qquad
    n \leftrightarrow p + e^- + \bar{\nu}_e
\end{equation}
keep neutrons and protons in chemical equilibrium, with
$n_n/n_p=e^{-\Delta m/T}$ and $\Delta m=m_n-m_p=1.293$ MeV. The total
weak-interaction rate scales as~\cite{Bernstein:1988ad,Kolb:1990vq}
\begin{equation}
    \Gamma_w \approx A\, G_F^2\, T^5\,,
\end{equation}
where $A$ is a numerical coefficient encoding the phase-space integrals over
the Fermi--Dirac distributions of $e^\pm$ and $\nu_e$.
In the instanteneous approximation, freeze-out occurs when $\Gamma_w(T_f)=H(T_f)$. During radiation domination,
taking $g_*=10.75$ relativistic degrees of freedom at $T\sim1$ MeV, the GR
Hubble rate is
\begin{equation}\label{eq:H_rad}
    H_\mathrm{GR}(T) = \alpha\, T^2\,, \qquad
    \alpha \equiv \sqrt{\frac{8\pi^3 G\, g_*}{90}} = 1.66\,\sqrt{g_*}\;\frac{1}{M_\mathrm{Pl}}\,,
\end{equation}
which gives $H_\mathrm{GR}(T_f)\approx0.434\;\mathrm{s}^{-1}$ at
$T_f\approx0.8$~MeV~\cite{Bernstein:1988ad,Mukhanov:2005sc}.
In the modified theory, Eq.~\eqref{eq:H_mod} instead gives
\begin{equation}\label{eq:H_mod_T}
    H(T) = \frac{\alpha\, T^2}{\sqrt{1 + \alpha^2\ell^2\, T^4}}\,,
\end{equation}
which interpolates between the GR behaviour $H\approx\alpha T^2$ at low
temperature, $\alpha\ell T^2\ll1$, and a de~Sitter plateau $H\to1/\ell$ at
high temperature, $\alpha\ell T^2\gg1$.

Let us now compute the shift $\Delta T_f$ induced by this modified expansion
history. We denote by $T_f$ the GR freeze-out temperature, defined by
$\Gamma_w(T_f)=H_\mathrm{GR}(T_f)$, and write the modified value as
$T_f^{\rm mod}=T_f+\Delta T_f$. The new freeze-out condition is
\begin{equation}
    \Gamma_w(T_f + \Delta T_f) = H_\mathrm{mod}(T_f + \Delta T_f)\,.
\end{equation}
Writing $H_\mathrm{mod}=H_\mathrm{GR}(1+\delta)$, with
$\delta\approx-\alpha^2\ell^2T^4/2$ from Eq.~\eqref{eq:deltaH}, and expanding
both sides to first order in $\ell^2$, one finds
\begin{equation}
    \Gamma_w(T_f)\!\left(1 + \frac{5\Delta T_f}{T_f}\right) 
    = H_\mathrm{GR}(T_f)\!\left(1 + \frac{2\Delta T_f}{T_f} + \delta\right),
\end{equation}
where we used $\Gamma_w\propto T^5$ and $H_\mathrm{GR}\propto T^2$. Terms of order $\Delta T\,\ell^2$ have been neglected, since $\Delta T$ is itself expected to be proportional to $\ell^2$. Using the GR relation $\Gamma_w(T_f)=H_\mathrm{GR}(T_f)$, we obtain
\begin{equation}\label{eq:DTf}
    \frac{\Delta T_f}{T_f} = \frac{\delta}{3} 
    = -\frac{\alpha^2\ell^2 T_f^4}{6}
\end{equation}
Because $\delta<0$, freeze-out occurs at a \emph{lower} temperature: the slower expansion allows the weak interactions to remain in equilibrium for longer, driving the $n/p$ ratio closer to zero.

\subsubsection{Change in the helium abundance}

The primordial ${}^4$He mass fraction is~\cite{Kolb:1990vq,Weinberg:2008zzc}
\begin{equation}\label{eq:Yp_formula} 
    Y_p = \left. 2\frac{n_n}{n_n+n_p}\right|_{T=T_\mathrm{nuc}}=2\,X_n(T_\mathrm{nuc}) = 2\,X_n(T_f)\,e^{-\Delta t/\tau_n}\,\end{equation}
where $\tau_n=878.4\pm0.5$~s is the neutron
lifetime~\cite{PDG2024}, and $\Delta t$ denotes the time elapsed between $T_f$
and the onset of nucleosynthesis at $T_\mathrm{nuc}$.
There are two contributions to the change in the final helium abundance, $\Delta Y_p$.

\paragraph{(i) Shift in $X_n(T_f)$.}
The equilibrium neutron fraction at freeze-out is
$X_n=1/(1+n_p/n_n)=1/(1+e^q)$, with $q=\Delta m/T_f$. Perturbing this
expression gives
\begin{equation}
    \Delta X_n(T_f) = \frac{d X_n}{dT_f}\Delta T_f=\frac{q\,e^q}{(1+e^q)^2}\frac{\delta}{3}= X_n(T_f)\frac{q\,e^q}{(1+e^q)}\frac{\delta}{3} ,
\end{equation}

\paragraph{(ii) Longer neutron decay time.}
The interval between $T_f$ and $T_\mathrm{nuc}$ is
$\Delta t=\int_{T_\mathrm{nuc}}^{T_f}dT/(HT)$. Since the modified expansion
rate is smaller, $\Delta t$ is longer and more neutrons decay:
\begin{equation}
\begin{aligned}
    \Delta(\Delta t)=&\frac{\Delta T_f}{H_f T_f}-\int_{T_{\mathrm{nuc}}}^{T_f} \frac{\delta(T)}{H_{\mathrm{GR}}(T) T} dT 
 =\frac{\delta_f}{3 H_f}-\frac{\delta_f}{2 H_f}\left[1-\left(\frac{T_{\mathrm{nuc}}}{T_f}\right)^2\right] \\
& =-\frac{\delta_f}{6 H_f}\left[1-3\left(\frac{T_{\mathrm{nuc}}}{T_f}\right)^2\right] .
\end{aligned}
\end{equation}

Both effects lower $X_n$, and hence $Y_p$, when $\delta<0$.
Combining them, the total shift in the helium abundance is
\begin{equation}
    \label{eq:DYp_full}
    \begin{aligned}
    \Delta Y_p &= 2 X_n(T_f)\,e^{-\Delta t/\tau_n}\left[
    \frac{q\,e^q}{1+e^q}
    + \frac{1-3 (T_{\text{nuc}}/T_f)^2}{2 \tau_n H_{\rm GR}(T_f)}
    \right]\frac{\delta}{3} \\
    &= Y_p \left[
    \frac{q\,e^q}{1+e^q}
    + \frac{1-3 (T_{\text{nuc}}/T_f)^2}{2 \tau_n H_{\rm GR}(T_f)}
    \right]\frac{\delta}{3}.
    \end{aligned}
\end{equation}
To evaluate this expression, we take $\Delta m=1.293$~MeV and $\tau_n\simeq878$~s.\footnote{The uncertainties on $\Delta m$ and $\tau$ are negligible compared with the uncertainty on $T_f$ and with the observational uncertainty on $\Delta Y_p$.} The dominant uncertainty in this estimate arises from the instantaneous treatment of freeze-out. Since the freeze-out is not really an instantaneous process and different theoretical approximations can be made, $T_f$ can range between $(0.7,0.9)$ ~MeV \cite{Bernstein:1988ad,Pitrou:2018cog}. Assuming an apprimate value of $T_f\sim0.8 $ Mev we find:
\begin{equation}\label{eq:DYp_delta}
  \Delta Y_p \approx - 0.04 s^{-2}  \ell^2 Y_p 
\end{equation}

\subsubsection{Constraint on $\ell$}

The current observational determination of $Y_p$ is~\cite{Aver:2026dxv}
\begin{equation}
    Y_p^\mathrm{obs} = 0.2458 \pm 0.0013. 
\end{equation}

The corresponding theoretical prediction based on the Planck baryon density is~\cite{Aver:2026dxv,Planck2018}
\begin{equation}
     Y_p^\mathrm{theo} = 0.2467 \pm 0.0002\,.
\end{equation}
The quoted uncertainty includes the propagation of the baryon density through the baryon-to-photon ratio $\eta$. Since $Y_p$ depends only logarithmically on $\eta$ through $T_\mathrm{nuc}$~\cite{Kolb:1990vq}, this uncertainty is negligible compared with the observational one.
Using Eq.~\eqref{eq:DYp_delta} and requiring $Y_p^\mathrm{theo}(1+\Delta Y_p)$ to be compatible with the observational measurement gives
\begin{equation}
    0.2467(1- 0.04 \text{s}^{-2}  \ell^2  ) \geq 0.2445\,
\end{equation}

and therefore
\begin{equation}\label{eq:ell_BBN}
    \ell \lesssim 0.5 \text{ s} \sim 10^8  \text{m}
\end{equation}

Equation~\eqref{eq:ell_BBN} should be interpreted as an order-of-magnitude constraint within the instantaneous-freeze-out approximation. A precision bound would require the modified $H(T)$ to be included throughout a complete BBN calculation. Such calculations incorporate radiative, Coulomb, finite-nucleon-mass, finite-temperature, and plasma corrections to the weak rates, together with non-instantaneous freeze-out and a nuclear-reaction network~\cite{Dicus:1982bz,Esposito:1999,Pitrou:2018cog}.

\subsubsection{Generalization}
The same calculation for theories with higher $n$ gives
\begin{equation}
     \ell \lesssim \frac{1}{\sqrt{n}}0.5 s \sim \frac{1}{\sqrt{n}} \times 10^8 m.
\end{equation}
Thus, among this family, the $n=1$ theory is the least constrained.
\subsection{Effective number of neutrinos}\label{sec:Neff}
The effective number of neutrino species, $N_\mathrm{eff}$, parametrises the radiation energy density after $e^+e^-$ annihilation according to
\begin{equation}
    \rho_\mathrm{rad} = \rho_\gamma\left[1 + \frac{7}{8}
    \left(\frac{4}{11}\right)^{4/3} N_\mathrm{eff}\right].
\end{equation}
The modern Standard Model prediction is $N_\mathrm{eff}^\mathrm{SM}=3.0440$~\cite{Froustey:2020mcq}. The fact that this value exceeds the naive expectation of $3$ is a consequence of non-instantaneous neutrino decoupling. When the $e^+e^-$ pairs annihilate at $T\sim m_e$, most of their entropy heats the photons, but a small residual fraction is transferred to neutrinos that have not yet fully decoupled~\cite{Mangano:2005cc,Froustey:2020mcq}. The resulting excess, $\Delta N_\mathrm{eff}^\mathrm{SM}=0.044$, is controlled by the residual efficiency of the processes $\nu e\to\nu e$ and $\nu\bar\nu\leftrightarrow e^+e^-$ relative to the Hubble expansion rate around the epoch of $e^+e^-$ annihilation. In the cosmology considered here, $H$ is smaller than in GR at fixed temperature. Neutrinos therefore remain coupled for a longer interval, the residual entropy transfer is enhanced, and $N_\mathrm{eff}$ is expected to be shifted further above its Standard Model value.

\begin{figure}
    \centering
    \includegraphics[width=0.55\linewidth]{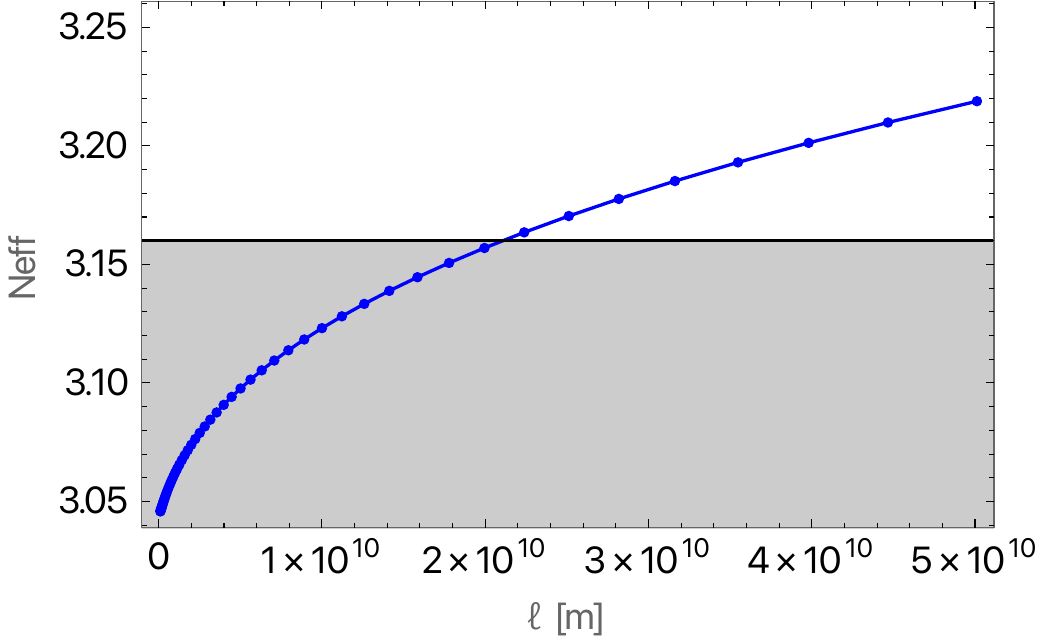}
    \caption{Effective number of neutrino species as a function of the regularisation scale $\ell$. The horizontal band corresponds to the Planck 2018 CMB+BAO $1 \sigma$ constraint.}
    \label{fig:Neff}
\end{figure}

We evolve neutrino decoupling with the modified $H(T)$ using the reduced thermodynamic treatment of Ref.~\cite{EscuderoAbenza:2020cmq}, in which the relevant species are approximated by equilibrium distributions specified by temperatures and chemical potentials. Figure~\ref{fig:Neff} shows the resulting value of $N_{\text{eff}}$ as a function of the regularisation scale $\ell$.

The Planck 2018 CMB+BAO constraint\footnote{The Planck value of $N_\mathrm{eff}$ is inferred under the assumption of a GR expansion history, but it remains applicable in the present setting. The modification considered here becomes sizeable only at early times, whereas the CMB constrains $N_\mathrm{eff}$ through the expansion history around recombination and at later epochs. For the values of $\ell$ relevant here, the direct correction to $H(z)$ during the CMB era is negligible. } , $N_\mathrm{eff}=2.99\pm0.17$ at $1\sigma$~\cite{Planck2018}, then gives
\begin{equation}\label{eq:ell_Neff}
   \ell \lesssim 2\times10^{10}\;\mathrm{m}\,.
\end{equation}

\subsection{Late-time observations}\label{sec:CC}

Cosmic chronometers provide an example of a late-time cosmological probe.
Through the differential-age method, they yield a 
model-independent determination of $H(z)$ at intermediate redshift,
$0.1\lesssim z\lesssim2$~\cite{Jimenez:2001gg}:
\begin{equation}
    H(z) = -\frac{1}{1+z}\frac{dz}{dt}\,,
\end{equation}
where $dz/dt$ is inferred from the age difference between passively evolving
galaxies at nearby redshifts.

In the presence of matter, radiation, and a cosmological constant,
Eq.~\eqref{eq:H_mod} becomes
\begin{equation}\label{eq:H_full}
    H^2(z) = \frac{H_\mathrm{GR}^2(z)}{1 + H_\mathrm{GR}^2(z)\,\ell^2}\,\sim H^2_{GR}(z)(1-H_{GR}^2(z) \ell^2),
\end{equation}
with
\begin{equation}
    H_\mathrm{GR}^2(z) = H_0^2\left[\Omega_r(1+z)^4 + \Omega_m(1+z)^3 + \Omega_\Lambda\right].
\end{equation}
Let us stress once more that the standard relations
$\rho_r\propto a^{-4}$, $\rho_m\propto a^{-3}$, and
$\rho_\Lambda=\mathrm{const}$ are preserved, since they follow from
$\nabla_\mu T^{\mu\nu}=0$, which holds identically in the present framework.
Likewise, $T\propto1/a$ continues to hold because it follows from
thermodynamics and energy conservation, rather than from the Friedmann
equation.

At $z\lesssim2$, one has $H_{GR}\sim10^{-18}$~s$^{-1}$ and therefore $H_{GR}^2\ell^2\sim10^{-20}$ even when $\ell$ saturates the BBN bound. The modification is thus entirely negligible at late times. Consequently, the values of $\Omega_m$, $\Omega_\Lambda$, and $H_0$ inferred from late-time observations such as cosmic chronometers, Type-Ia supernovae and the local distance ladder, are unaffected and may be used directly.

\section{Conclusions}
Within a single spherically symmetric framework, we have derived independent constraints on a gravitational regularisation scale $\ell$ from black-hole physics and cosmology. The construction reviewed in Sec.~\ref{sec:vacuum} allows the same deformation of the Einstein tensor to generate both regular black holes and regular Friedmann--Lema\^itre--Robertson--Walker cosmologies. The parameter $\ell$ consequently plays a dual geometric role: it fixes the de~Sitter curvature of the black-hole core, $\Lambda_\mathrm{eff}=3/\ell^2$, and caps the cosmological expansion rate at $H_\mathrm{max}=1/\ell$, replacing the Big Bang singularity with an emergent de~Sitter phase in the asymptotic past.

The bounds obtained in the black-hole and cosmological sectors are collected in Table~\ref{tab:summary}. Black-hole observations constrain the dimensionless ratio $\ell/M$.  Cosmological observables, by contrast, constrain $\ell$ directly.

\begin{table}[h]
\centering
\renewcommand{\arraystretch}{1.5}
\setlength{\arrayrulewidth}{0.5pt}
\setlength{\extrarowheight}{7pt}
\begin{tabular}{cc}
\toprule
\textbf{Observable} & \textbf{Bound} \\
\hline
\vcell{QNM ringdown ($M\sim100\,M_\odot$)   }
& \shortstack{$\ell/M\lesssim0.44$ $\Rightarrow\;\ell\lesssim10^5\,\mathrm{m}$} \\ \hline

\vcell{Tidal deformability}
& Not yet competitive \\
\hline
\vcell{EHT shadow ($M\sim10^6\,M_\odot$)}
& \shortstack{
$\ell/M\lesssim\mathcal{O}(1)$
$\Rightarrow\;\ell\lesssim10^9\,\mathrm{m}$} \\
\hline
\vcell{Helium abundance $Y_p$}
& $\ell\lesssim10^8\,\mathrm{m}$ \\
\hline
\vcell{Effective number of neutrinos}
& $\ell\lesssim10^{10}\,\mathrm{m}$ \\
\hline
\shortstack{Cosmic chronometers}
& Not competitive \\
\bottomrule
\end{tabular}
\caption{Summary of the order-of-magnitude bounds on the regularisation scale $\ell$.}
\label{tab:summary}
\end{table}

Beyond the numerical bounds themselves, the observables for which we have computed a signed shift display a coherent pattern within the models considered here. The static shadow radius is smaller than its Schwarzschild counterpart, $\delta<0$; the test-field 220 quasinormal-mode frequency is shifted upwards for the polynomial regular-black-hole examples analysed; the analytic freeze-out estimate suppresses the primordial helium abundance, $\Delta Y_p<0$; and the reduced neutrino-decoupling calculation enhances the effective number of neutrino species, $\Delta N_\mathrm{eff}>0$.\\
Several developments would sharpen and extend the present analysis. In the cosmological sector, we found an emergent de Sitter phase. If this phase is associated with primordial inflation, current measurements of the scalar spectrum and limits on primordial tensor modes could provide much stronger constraints on \(\ell\) than those obtained from observations of stellar-mass black holes, owing to the higher curvatures involved. However, translating these observations into bounds requires determining the dynamics of scalar and tensor perturbations and their evolution into the radiation era. Such an analysis requires knowledge of the full dynamics of the theory and lies beyond the spherically symmetric treatment presented here. On the black-hole side, both rotation and genuine gravitational perturbations should be incorporated explicitly. Tidal-deformability constraints, although not yet competitive, are expected to improve with future detectors and extreme mass ration inspirals observations. Finally, replacing the sequential, one-observable-at-a-time bounds used here with a joint statistical analysis of all the observables considered in this work would permit a quantitative assessment of their mutual coherence and could yield a genuinely combined constraint on $\ell$ across the two sectors.
\section{Acknowledgements}
VV is grateful for the hospitality of Perimeter Institute where part of this work was carried out. Research at Perimeter 
Institute is supported in part by the Government of Canada through the Department of Innovation, Science and 
Economic Development and by the Province of Ontario through the Ministry of Colleges and Universities. This work 
was supported by a grant from the Simons Foundation (1034867, Dittrich).

\bibliography{ref_fixed}

\end{document}